\documentclass[reprint,superscriptaddress,amsmath,amssymb,floatfix,aps]{revtex4-2}
\usepackage{graphicx}%
\usepackage{dcolumn}%
\usepackage{bm}%
\usepackage{xcolor}
\usepackage{url}
\usepackage{lineno}
\usepackage{xr}
\usepackage{cleveref}
\usepackage{multibib}
\newcites{SM}{SM References}
\Crefname{figure}{Fig.}{Figs.}
\Crefname{equation}{Eq.}{Eqs.}

\begin{document}
\title{The Direct Detection of Radiative Photons in Electron Scattering}
\newcommand*{\ANL}{Argonne National Laboratory, Lemont, Illinois 60439, USA}
\newcommand*{\ANLindex}{1}
\affiliation{\ANL}
\newcommand*{\MSU}{Mississippi State University, Mississippi State, Mississippi 39762, USA}
\newcommand*{\MSUindex}{2}
\affiliation{\MSU}
\newcommand*{\SU}{Shandong University, Qingdao, Shandong 266237, China}
\newcommand*{\SUindex}{3}
\affiliation{\SU}
\newcommand*{\UVA }{University of Virginia, Charlottesville, Virginia 22903, USA}
\newcommand*{\UVAindex}{4}
\affiliation{\UVA}
\newcommand*{\Duke}{Duke University, Durham, North Carolina 27708, USA}
\newcommand*{\Dukeindex}{5}
\affiliation{\Duke}
\newcommand*{\TUNL}{Triangle Universities Nuclear Laboratory, Durham, NC 27708, USA}
\newcommand*{\TUNLindex}{6}
\affiliation{\TUNL}
\newcommand*{\NCAT }{North Carolina A \& T State University, Greensboro, North Carolina 27411, USA}
\newcommand*{\NCATindex}{7}
\affiliation{\NCAT}
\newcommand*{\JLAB }{Thomas Jefferson National Accelerator Facility, Newport News, Virginia 23606, USA}
\newcommand*{\JLABindex}{8}
\affiliation{\JLAB}
\newcommand*{\UNC }{University of North Carolina, Wilmington, North Carolina 28403, USA}
\newcommand*{\UNCindex}{9}
\affiliation{\UNC}
\newcommand*{\ODU }{Old Dominion University, Norfolk, Virginia 23529, USA}
\newcommand*{\ODUindex}{12}
\affiliation{\ODU}
\newcommand*{\UM }{University of Massachusetts, Amherst, Massachusetts 01003, USA}
\newcommand*{\UMindex}{13}
\affiliation{\UM}
\newcommand*{\HU }{Hampton University, Hampton, Virginia 23669, USA}
\newcommand*{\HUindex}{14}
\affiliation{\HU}
\newcommand*{\UWF}{
University of West Florida, Pensacola, Florida 32514, USA}
\newcommand*{\UWFIndex}{19}
\affiliation{\UWF}
\newcommand*{\UB}{
University of Bonn Regina-Pacis-Weg 3 53113 Bonn Germany}
\newcommand*{\UBIndex}{20}
\affiliation{\UB}

\author{Z.~Xu}\affiliation{\ANL}
\author{C.~Peng}\affiliation{\ANL}
\author{D. Dutta}\affiliation{\MSU}
\author{W.~Xiong}\affiliation{\SU}
\author{X.~Bai}\affiliation{\UVA}
\author{J.~Zhou}\affiliation{\ANL}\affiliation{\Duke}\affiliation{\TUNL}
\author{V.~Khachatryan}\affiliation{\Duke}\affiliation{\TUNL}\affiliation{\MSU}
\author{T.~J.~Hague}\affiliation{\NCAT}
\author{H.~Gao}\affiliation{\Duke}\affiliation{\TUNL}
\author{A.~Gasparian}\affiliation{\NCAT}
\author{N.~Liyanage}\affiliation{\UVA}
\author{E.~Pasyuk}\affiliation{\JLAB}
\author{L.~Ye}\affiliation{\MSU} 
\author{K.~Gnanvo}\affiliation{\UVA}
\author{C.~Gu}\affiliation{\Duke}
\author{D.~W. Higinbotham}\affiliation{\JLAB}
\author{Z.~Ye}\affiliation{\Duke}\affiliation{\ANL}
\author{K.~Adhikari}\affiliation{\MSU}  
\author{H.~Bhatt}\affiliation{\MSU} 
\author{D.~Bhetuwal}\affiliation{\MSU}
\author{J.~Brock}\affiliation{\JLAB}
\author{V.~Burkert}\affiliation{\JLAB}
\author{C.~Carlin}\affiliation{\JLAB} 
\author{A.~Deur}\affiliation{\JLAB} 
\author{L.~El-Fassi}\affiliation{\MSU} 
\author{L.~Gan}\affiliation{\UNC}
\author{M.~L.~Kabir}\affiliation{\MSU}
\author{A.~Karki}\affiliation{\MSU}
\author{C.~Keith}\affiliation{\JLAB} 
\author{V.~Lagerquist}\affiliation{\ODU}\affiliation{\UB}
\author{I.~Larin}\affiliation{\UM}\affiliation{\JLAB}
\author{T.~Liu}\affiliation{\SU}\affiliation{\Duke}
\author{A.~Liyanage}\affiliation{\HU}
\author{J.~Maxwell}\affiliation{\JLAB} 
\author{D.~Meekins}\affiliation{\JLAB} 
\author{S.~J.~Nazeer}\affiliation{\HU} 
\author{V.~Nelyubin}\affiliation{\UVA} 
\author{H.~Nguyen}\affiliation{\UVA}  
\author{J.~Pierce}\affiliation{\JLAB}  
\author{M.~Shabestari}\affiliation{\UWF} 
\author{Y.~Zhang}\affiliation{\Duke}
\author{Z.~W.~Zhao}\affiliation{\Duke}

\begin{abstract}

Radiative photon emission is an intrinsic feature of electron scattering and must be understood for precision studies of nuclear and hadronic structure. 
Yet, accuracy of the related radiative corrections has never been validated directly in experiment.
We report the first direct measurement of radiative photons in M{\o}ller scattering at beam energies of 1.1 and 2.2 GeV in the Proton Radius (PRad) experiment at Thomas Jefferson National Accelerator Facility. 
By simultaneously detect the scattered electrons and radiated photons, we extract differential and double-differential cross sections over five center-of-mass scattering angles from $70^\circ$ to $90^\circ$.
The measured electron and radiative photon distributions are in good agreement with next-to-leading-order quantum electrodynamics predictions over the full kinematic ranges, establishing the first direct experimental results of the real-photon emission in radiative corrections in M{\o}ller scattering.
\end{abstract}

\maketitle

\section{Introduction}

Electron scattering experiments provide one of the cleanest and most precise probes of hadronic and nuclear structure~\cite{Gao2022,Karr2020,Lin2021}, as demonstrated over the past decades at Thomas Jefferson National Accelerator Facility (Jefferson Lab)~\cite{Burkert2018, ARRINGTON2022103985} and facilities worldwide~\cite{Bernauer2010,H1ZEUS2015}.
These measurements offer unique access to the strong interaction that binds quarks and gluons into nucleons and nuclei as described by Quantum Chromodynamics (QCD). 
Their final precision, however, depends on accurate treatment of higher-order electromagnetic effects.

Radiative photon emission is an intrinsic quantum-electrodynamic process in electron scattering and gives rise to the notorious ``radiative tail'' in the measured spectra. 
Modern precision lepton-scattering experiments, including high-precision measurements of the proton charge radius~\cite{weizhi19,magix,tpc} and lepton universality~\cite{muse}, rely on radiative-correction procedures to account for this effect. 
In practice, however, the radiative correction procedure can depend sensitively on the models used to calculate them.
For example, in inclusive $e$-$p$ cross sections at beam energies of a few GeV, different prediction can differ by more than 20\%~\cite{deCalan91},  with additional model dependence arising from the hadronic structure. 
These limitations motivate the validation of the correction procedures via direct access to 
the emitted radiative photons themselves.

The theoretical treatment of radiative corrections dates back to
Schwinger's calculation for electron scattering in a Coulomb potential~\cite{Schwinger49}. 
Since photons may be emitted with arbitrarily small energies, the cross section for a fixed final state diverges in the infrared limit~\cite{Bloch37}. 
Early treatments established the cancellation of infrared divergences between real and virtual photon contributions, and led to standard approaches based on soft-hard photon separation and covariant formulations~\cite{Bloch37,Yennie61,Mo69,Bardin77}. 
Modern calculations that retain the full electron-mass dependence have been developed for M{\o}ller ($e$-$e$) and elastic $e$-$p$ scattering~\cite{Akushevich:2015toa}, and have been implemented in dedicated next-to-leading-order (NLO) event generators~\cite{esepp}. 
The recently developed McMule framework further extends the calculation to next-to-next-to-leading order (NNLO)~\cite{mcmule}. 
Radiated photons have also been exploited experimentally in radiative-return measurements at  $e^+$ $e^-$ colliders~\cite{BaBar_ISR,KLOE_ISR,BESIII_ISR,Mihovilovic2017} to extract hadronic cross sections and form factors below the nominal center-of-mass energy, as well in electron-photon coincidence technique studing bremsstrahlung angular distributions~\cite{Hesbacher2025}.

Despite these theoretical and experimental advances, no experiment has directly measured differential cross sections for radiative photons in electron scattering. 
Even in the purely leptonic M{\o}ller process, radiative corrections have so far been tested only indirectly, through the consistency of the corrected electron observable. 
A prior attempt at the Hadron Electron Ring Accelerator (HERA) detected radiative $e$-$p$ elastic data at very small angles for luminosity monitoring~\cite{Krasny93,H1_1995}, but its precision was limited by restricted angular acceptance, substantial backgrounds, and beam-tilt uncertainties inherent to the collider environment. 
In this Letter, we present the first direct detection of radiative photons in $e$-$e$ M{\o}ller scattering at beam energies of 1.1 and 2.2~GeV at Jefferson Lab, and the first direct experimental validation of the real-photon emission component of the radiative correction in electron scattering.

\section{The Experiment}
This measurement uses data collected by the Proton Radius (PRad) experiment in Hall B at Jefferson Lab, whose apparatus is described in detail in Ref.~\cite{weizhi19}. 
Continuous-wave electron beams of 1.101~GeV and 2.143~GeV (hereafter referred as 1.1 and 2.2~GeV) were incident on a windowless, cryo-cooled hydrogen gas flow target with an areal density of $2 \times 10^{18}$~atoms/cm$^2$.
Particles emerging from the target traversed a vacuum chamber with a thin exit window before reaching two detector systems located 5.5~m downstream: a Gas Electron Multiplier (GEM) tracking plane, and a large-acceptance hybrid electromagnetic calorimeter (HyCal)~\cite{HyCal}.
The HyCal, composed of PbWO$_4$ crystals and Pb-glass modules and covers polar angles from approximately $0.3^{\circ}$ to $7.0^{\circ}$.
The windowless PRad target strongly suppresses initial state bremsstrahlung from interactions with target cell materials, so the observed radiative photons originate predominantly from scattering in hydrogen. 
Events were triggered by requiring an energy deposition in HyCal above approximately 50\% of the beam energy.

As HyCal is sensitive to electromagnetic shower with energy resolution $\sigma_E=2.6\%/\sqrt{E}$ in central PbWO$_4$ region, it enables simultaneous detection of electron and photons. 
The GEM detector provides an independent charged-particle track with a position resolution of 72~$\mu$m~\cite{weizhi19} that significantly improves the angular resolution. 
Photon candidates are identified as HyCal clusters without a matching GEM signal, while electron candidates are required to have matched GEM tracks.

Backgrounds from beamline components and residual gas were measured with empty-target runs, in which the target chamber was filled with hydrogen gas at very low pressure to mimic the residual gas in beamline. The background were subtracted using live-charge-weighted yields whose beam current was measured by the Hall~B Faraday cup to better than 0.1\%~\cite{clasnim}. 
A Monte Carlo Geant4-based simulation of the full detector response ~\cite{geant4} was developed, incorporating event generators for the M{\o}ller $e$-$e$ generator with NLO radiative corrections~\cite{Akushevich:2015toa, Gramolin:2014pva} and two-photon exchange contributions~\cite{Tomalak:2018ere, Tomalak:2015aoa, Tomalak:2014sva}.

\section{Direct Measurement of Radiative Photons}
\begin{figure}[!t]
\centerline{\includegraphics[width=0.45\textwidth]{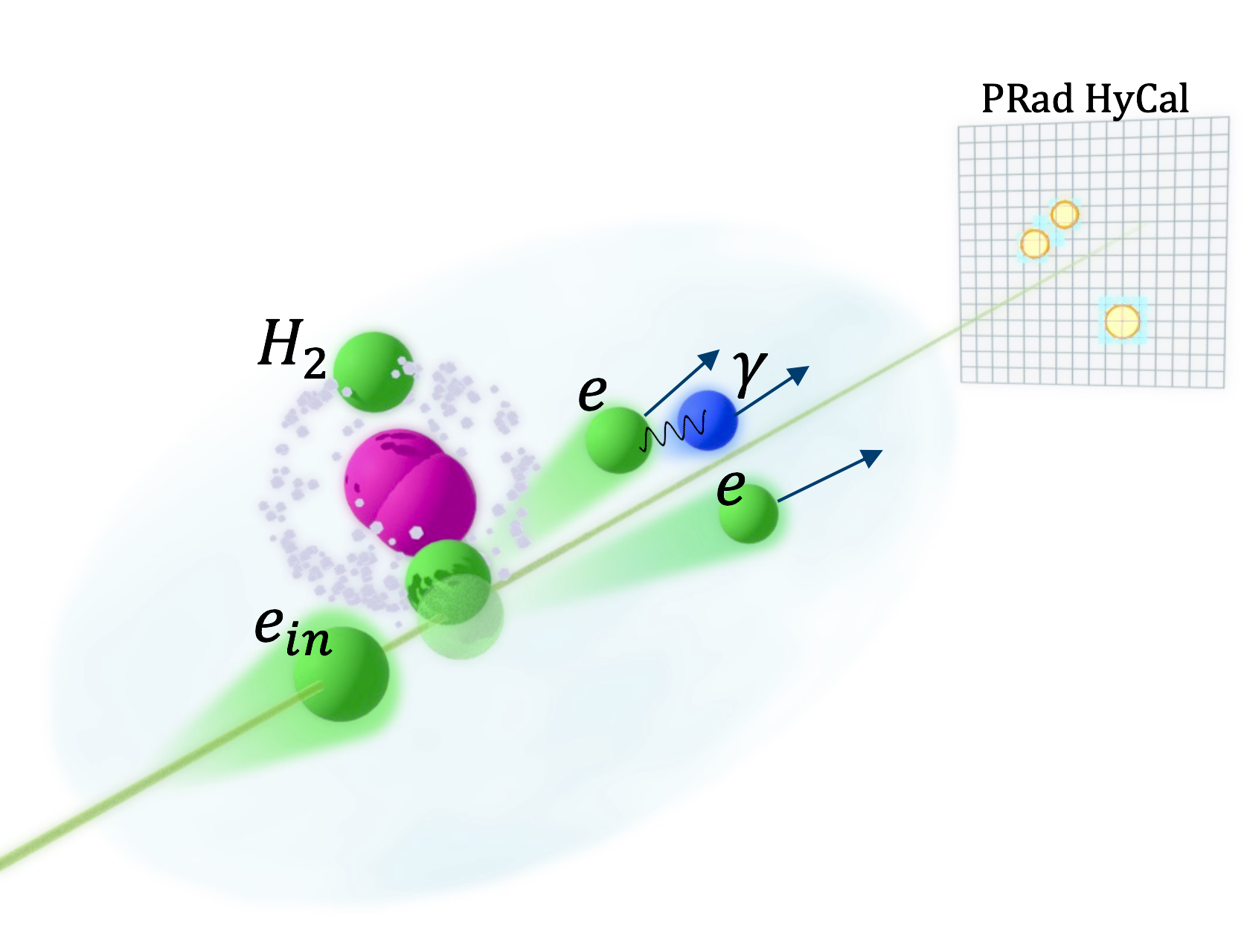}}
\caption{An illustration for a M{\o}ller scattering event with one radiative photon when electron scatters on gas $H2$ target at PRad Experiment. The PRad HyCal detector is located at $z=5.5~m$ downstream of the target chamber.}
\label{fig:cartoon}
\end{figure}
Radiative M{\o}ller events are selected by requiring two electrons and at least one photon candidate in coincidence, as illustrated in Fig.1~\ref{fig:cartoon}.
An elasticity requirement of total energy $E_{\mathrm{tot}}\in E_{\mathrm{beam}}\pm4\sigma_E$ is applied.
Events incident on the Tungsten absorbers shielding the innermost crystals are removed by requiring a polar angle $\theta>0.7^{\circ}$.
Only electrons and radiative photons with $E_{\gamma} > 35$~MeV are retained.
To suppress accidental coincidences, we require coplanarity constriants on the two-electron to be $\Delta\phi_{ee}>\pi/2$, and on the photon and the radiation electron as $\Delta\phi_{\gamma e^{\mathrm{rad}}}<\pi/6$, where $\phi$ is the azimuthal angle. 
The radiating electron $e^{\mathrm{rad}}$ is assigned by imposing transverse-momentum and energy conservation to choose the combination with the least $\chi^2$ value. 

The selected events are grouped into one symmetric and four asymmetric M{\o}ller configurations, corresponding to center-of-mass scattering angles $\theta_{\mathrm{CM}}=90^\circ, 85^\circ, 80^\circ, 75^\circ$, and $70^\circ$. The associated laboratory polar-angle cuts for the M{\o}ller electron rings at 1.1 and 2.2~GeV are listed in Table~\ref{tab:moller_angles}.
\begin{table}[htbp]
\centering
\caption{Electron polar angle cuts for symmetric and asymmetric M{\o}ller ring selection at beam energies of 1.1~GeV and 2.2~GeV.}
\label{tab:moller_angles}
\begin{tabular}{c c | c c | c c}
\hline
    &   &   \multicolumn{4}{c}{1.1~GeV~~~~~~~~~~~~\vline ~~~~~~~~~~~~2.2~GeV} \\  \hline   
Ring & $\theta_{\mathrm{CM}}$ &$e_1$ &$e_2$ & $e_1$ & $e_2$ \\
\hline
0 & 90 & $1.67$--$1.83^\circ$ & -- & $1.20$--$1.31^\circ$ & -- \\
1 & 85 & $1.53$--$1.67^\circ$ & $1.83$--$1.99^\circ$ & $1.10$--$1.20^\circ$ & $1.31$--$1.43^\circ$ \\
2 & 80 & $1.40$--$1.53^\circ$ & $1.99$--$2.18^\circ$ & $1.00$--$1.10^\circ$ & $1.43$--$1.56^\circ$ \\
3 & 75 & $1.28$--$1.40^\circ$ & $2.18$--$2.38^\circ$ & $0.92$--$1.00^\circ$ & $1.56$--$1.71^\circ$ \\
4 & 70 & $1.17$--$1.28^\circ$ & $2.38$--$2.62^\circ$ & $0.84$--$0.92^\circ$ & $1.71$--$1.87^\circ$ \\
\hline
\end{tabular}
\end{table}

The selected sample is dominated by final-state radiation (FSR). 
The photons from initial state radiation (ISR) are produced at a comparable rate, but fall outside the detector acceptance as they are predominantly along the beam direction.
The coplanarity and elasticity cuts further suppress the residual ISR contribution to $<1\%$, as estimated from simulation

A purity correction is applied on measured yields to account for the contamination from non-radiative two-electron events that are misidentified as containing a radiative photon.  
The corrections are determined from simulation-derived migration probabilities between the $2e$ and $2e1\gamma$ events, which are constrained by the corresponding yields of measured electron and photon. 
The estimated purity is approximately 93\% at 1.1~GeV and 89\% at 2.2~GeV, with a ring-to-ring variation of about 1\%.
The yield is then unfolded with an energy and angle normalized migration matrix that are derived from Geant4 simulations of the radiative M{\o}ller events ~\cite{Akushevich:2015toa} and reconstructed using the same selection criteria as applied to the data. 
The yield spectra are calibrated aligning to the known M{\o}ller electron peak positions.
A 4\% scale correction is applied to the photon energy in the migration matrix to account for residual differences between data and simulation. 
Closure tests with simulated events confirm that the unfolding procedure reproduces the input distributions within statistical uncertainties. 
Acceptance and efficiency corrections are subsequently applied using the ratio of reconstructed to generated yields.

The corrected yields ($N$) are converted into differential and double differential cross sections through converstion,
\begin{equation}
\frac{d\sigma}{dE} = \frac{N_{\text{corrected}}}{L_{\text{sim}} \cdot \Delta E \cdot R},
\end{equation}
\begin{equation}
\frac{d^2\sigma}{dE\,d\theta'_{FSR}} = \frac{N_{\text{corrected}}}{L_{\text{sim}} \cdot \Delta E \cdot \Delta\theta'_{FSR} \cdot R},
\end{equation}
where $L_{\text{sim}} = 0.11~\text{b}^{-1}$ at 1.1~GeV and $0.14~\text{b}^{-1}$ at 2.2~GeV is the simulation luminosity, $\Delta E$ is the energy bin width, $\Delta\theta_{FSR}$ is the lowest order approximation or Born-level Final-State Radiation (FSR) angular bin width, and $R = N_{\text{data}}/N_{\text{sim}}$ accounts for the data-to-simulation yield ratio.
The ratio $R$ is determined independently for each ring at each beam energy from the data-to-simulation ratio at the M{\o}ller peak. In all case, $R < 0.1$ at 1.1~GeV and $R < 0.2$ at 2.2~GeV. 
In double differential corss section, the Born-level FSR angle is defined as the polar angle of the reconstructed pre-radiation electron momentum,
\begin{equation}
\theta'_{\mathrm{FSR}} =
\arctan\!\left(
\frac{
\left|\vec{p}_{e,\perp} + \vec{p}_{\gamma,\perp}\right|
}{
p_{e,z} + p_{\gamma,z}
}
\right)\,,
\end{equation}
where all momenta are measured in the laboratory frame.

Systematic uncertainties are evaluated from the root-mean-square deviation of the extracted cross section under variations of the kinematic selection criterion, detector calibration, and correction procedure. 
The dominant contributions arise from the definition of the $\theta_{\mathrm{CM}}$ acceptance, including the ring width, ring-center position, and polar-angle boundary, each contributing at the 1\%--1.5\% level.
The correction for GEM identification inefficiency contributes about 1\%.
Other detector-related effects, including the hit position calibration, energy resolution, HyCal $z$-position, and coplanarity threshold, each contribute less than 0.5\%. 
Variations associated with beam conditions and empty target background subtraction remain below 0.5\%, while the model dependence is estimated to be 1\% from closure tests consistent with~\cite{weizhi19}.
All sources are treated as uncorrelated and combined in quadrature, yielding a systematic uncertainty of 1.7\% (2.4\%) for the photon total cross section at 1.1~(2.2)~GeV, 1.4\% (1.7\%) for the radiative electron total cross section, and 1.4\% (2.5\%) for the inclusive electron total cross section. A table of systematic uncertainties on integrated total cross-section is presented in the Supplementary Material Table~\ref{tab:sys_integrated}~\cite{supl}.

\section{Results}
\begin{figure}[!t]
\centerline{\includegraphics[width=0.5\textwidth]{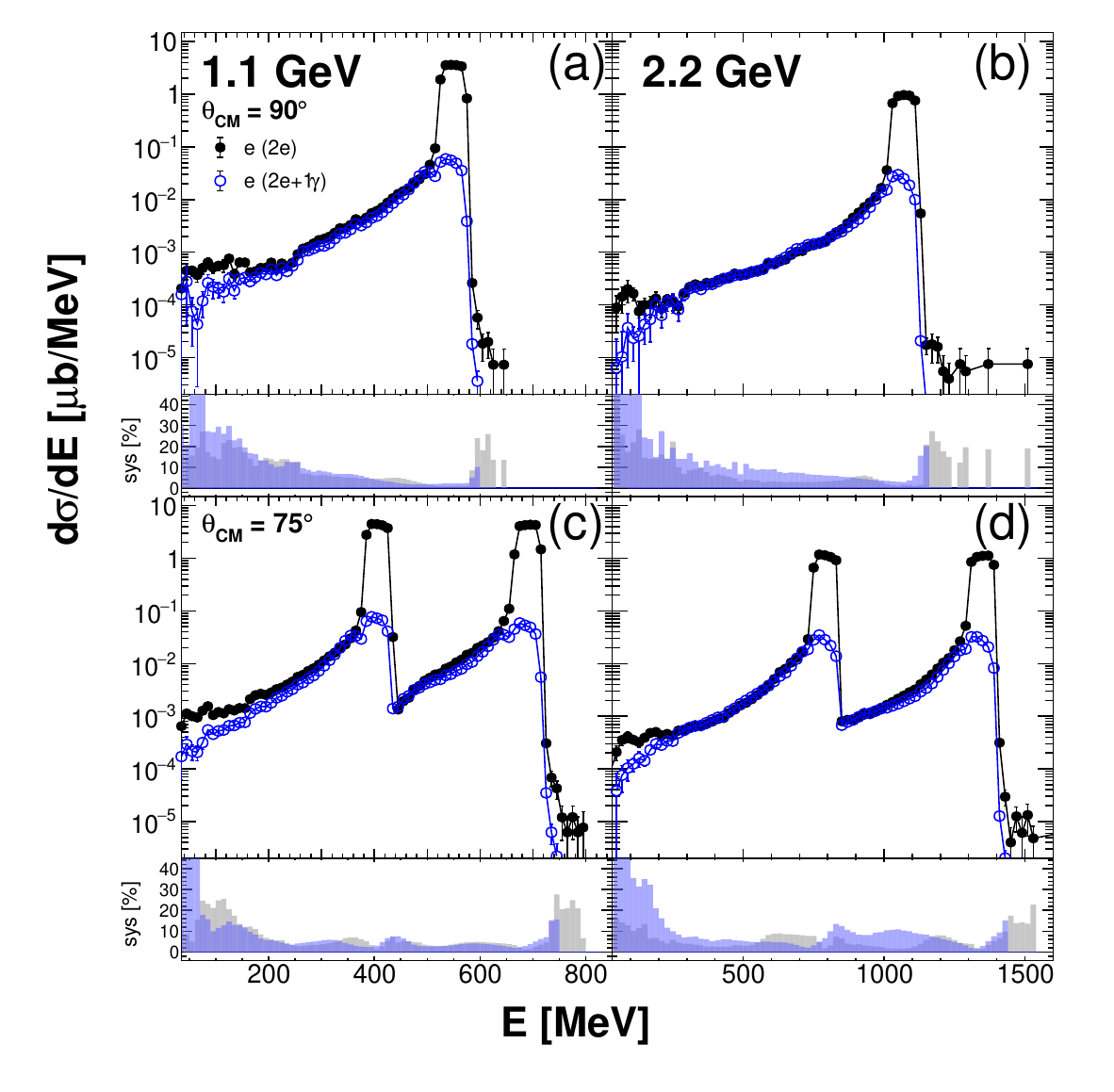}}
\caption{Differential cross sections $d\sigma/dE$ for inclusive M{\o}ller electrons detected in coincidence with two electrons only (black solid markers) and with two electrons plus at least one radiative photon (blue open markers), at beam energies of 1.1~GeV (left) and 2.2~GeV (right). Panels~(a) (b) show the symmetric configuration at $\theta_{\text{CM}} = 90^\circ$, and panels~(c) (d) the asymmetric configuration at $\theta_{\text{CM}} = 75^\circ$. The shaded bands in bottom panels represent the systematic uncertainty.}
\label{fig:ep_epg}
\end{figure}

Figure~\ref{fig:ep_epg} presents the measured electron energy spectra for M{\o}ller events with and without an identified radiative photon, at beam energies of 1.1 and 2.2~GeV. Results are shown for the symmetric ($\theta_{\text{CM}} = 90^\circ$) and one representative asymmetric ($\theta_{\text{CM}} = 75^\circ$) configuration, while the remaining three asymmetric rings are presented in the Supplementary Material Sec.~\ref{sec:supA}~\cite{supl}. 
The ratio of the inclusive M{\o}ller cross sections at the two beam energies varies between $1.95$--$1.98$ for the five M{\o}ller rings, consistent with the expected $\sigma \propto \alpha^2/s$ scaling, where $s = 2m_e(E_{\text{beam}} + m_e)$ is the square of the center-of-mass energy.
In addition, the peaks of the electron energy spectra are located at the expected values for symmetric and asymmetric M{\o}ller scattering.
The open blue markers show the contribution to the energy spectra from the radiative photon events. 
It is clear that direct detection of the radiated photon is essential to disentangle the radiative M{\o}ller process from the elastic M{\o}ller process.
The ratio of the radiative M{\o}ller cross section at the two beam energies is approximately 1.2, smaller than the elastic ratio, and are consistent with the expansion of the radiative photon phase space with increasing beam energy.

\begin{figure}[!t]
\centerline{\includegraphics[width=0.5\textwidth]{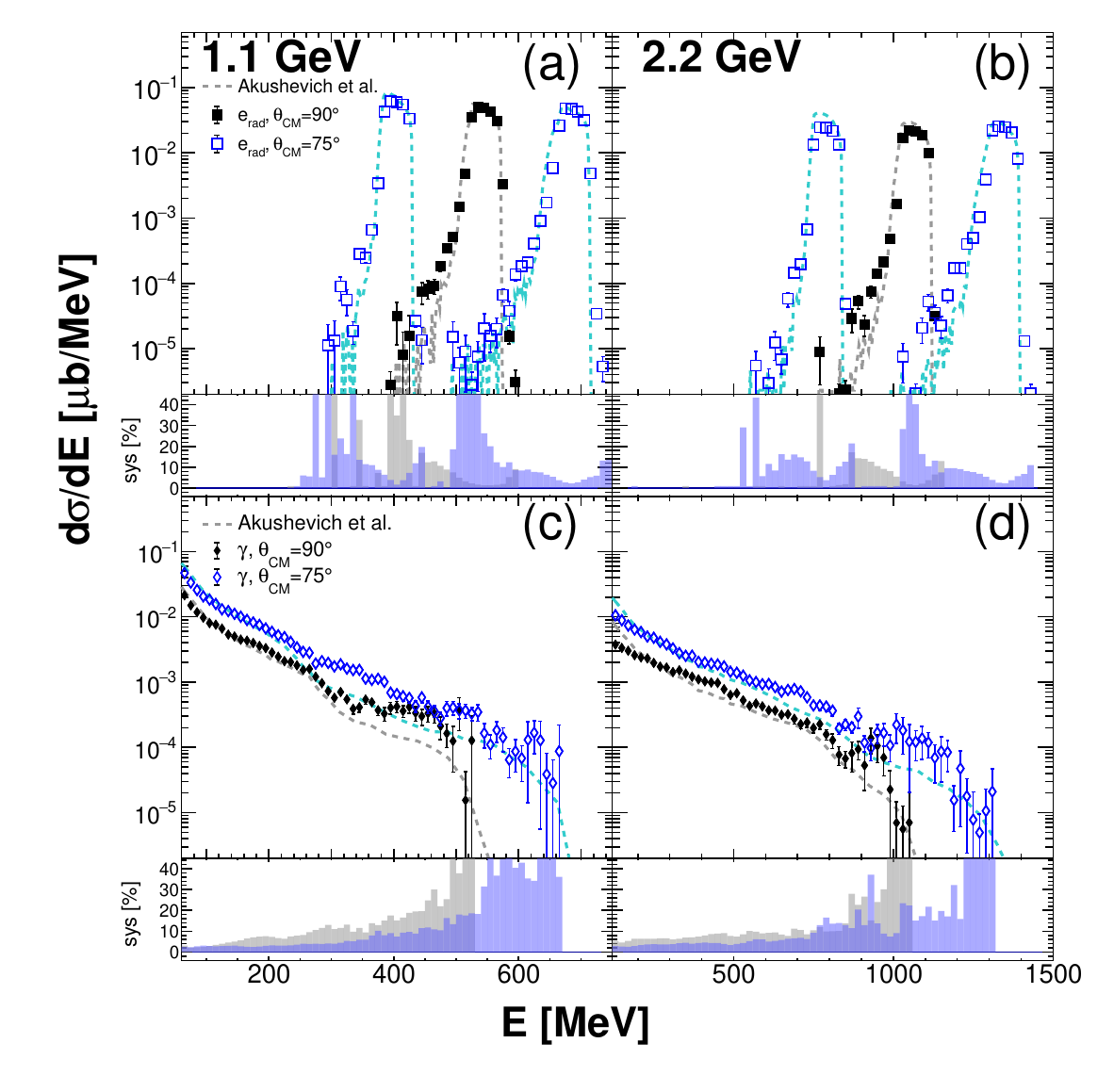}}
\caption{Differential cross sections $d\sigma/dE$ as a function of the reconstructed energy for different M{\o}ller ring configurations at beam energies of 1.1~GeV (left) and 2.2~GeV (right). 
Panels~(a,b) show
the energy spectrum of the electron identified with radiative photon emission, and panels~%
(c,d)
show the radiated photon energy spectrum. The dashed curves correspond to the NLO QED calculations of Akushevich~\textit{et al.}~\cite{Akushevich:2015toa}. The shaded bands in bottom panels represent the systematic uncertainty.}
\label{fig:moll1}
\end{figure}

Figure~\ref{fig:moll1} presents the differential cross sections $d\sigma/dE$ as a function of the reconstructed energy for the radiative M{\o}ller events at two beam energies of 1.1 and 2.2~GeV. 
Fig~\ref{fig:moll1}(a) and (b) display the $d\sigma/dE$ distribution of the electron identified with radiative photon emission. 
The symmetric configuration exhibits a single dominant peak at the M{\o}ller endpoint energy, while the asymmetric configuration shows a characteristic two-peak structure corresponding to the forward and backward scattered electrons. 
Fig.~\ref{fig:moll1}~(c) and~(d) show the radiated photon energy spectrum.
The measured peak positions and magnitudes agreed well with the NLO QED calculations of Akushevich~\textit{et al.}~\cite{Akushevich:2015toa}.

The radiated photon energy spectra in Fig.~\ref{fig:moll1}~(c) and~(d) exhibits an approximately $1/E_{\gamma}$ dependence characteristic of QED radiative photon emission and are highest in the soft-photon region. 
The measured cross sections agree with the NLO QED calculations of Akushevich~\textit{et al.}~\cite{Akushevich:2015toa} in the soft-photon region within the combined statistical and systematic uncertainties.
At higher photon energies, the measured cross section exceeds the calculation, where the uncertainties at these higher energies are too large to be conclusive. 
Possible contamination from misidentified electrons and/or ISR could be responsible for the measured excess, as hinted by the location of the enhancement 
directly under the electron peak.
Nevertheless, this establishes the first direct detection of the real-photon emission spectrum in radiative corrections of an electron scattering experiment, with results in good agreement with the NLO QED calculation.

\begin{figure}[!t]
\centerline{\includegraphics[width=0.48\textwidth]{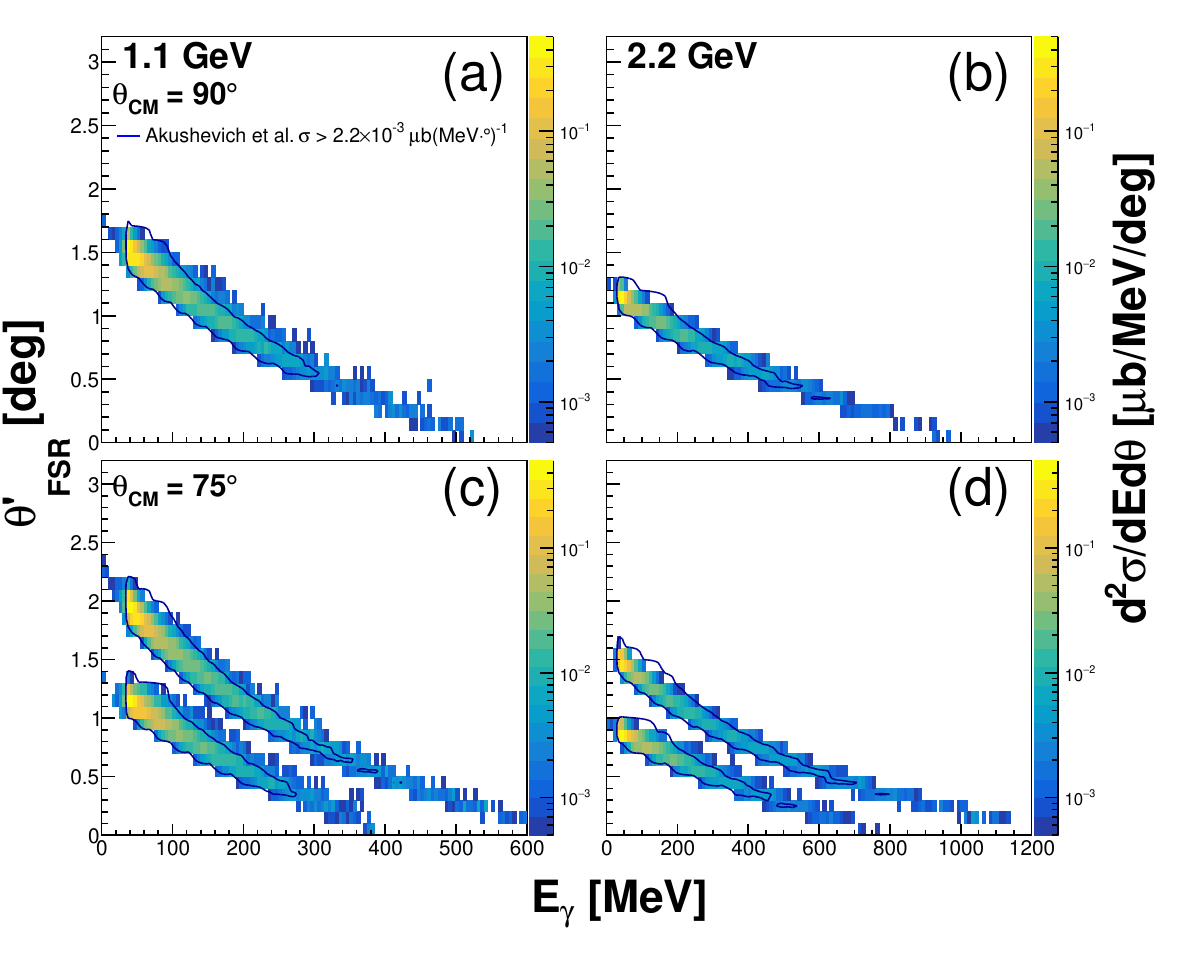}}
\caption{Double-differential cross sections $d^2\sigma/(dE_\gamma\,d\theta'_{\text{FSR}})$ as a function of the radiated photon energy $E_\gamma$ and the Born-level FSR angle $\theta'_{\text{FSR}}$ for different M{\o}ller ring configurations at beam energies of 1.1~GeV (left) and 2.2~GeV (right). (a,b) represents $\theta_{\text{CM}} = 90^\circ$ and (c,d) are for $75^\circ$. 
The dark contour line indicates the region where the NLO QED calculation of Akushevich~\textit{et al.}~\cite{Akushevich:2015toa} predicts $d^2\sigma/(dE_\gamma\,d\theta'_{\text{FSR}}) > 2.2 \times 10^{-3}$~$\mu$b\,(MeV$\cdot$deg)$^{-1}$.}
\label{fig:moll2}
\end{figure}

Figure~\ref{fig:moll2} presents the double-differential cross section $d^2\sigma/(dE_\gamma\,d\theta'_{\text{FSR}})$ as a function of the radiated photon energy $E_\gamma$ and the FSR-Born angle $\theta'_{\text{FSR}}$ for two representative center-of-mass angles at the two beam energies. 
The FSR-Born angle removes the kinematic deflection caused by final-state radiation and maps each radiative event back to an equivalent elastic scattering angle, providing a direct connection to the Born-level M{\o}ller cross section. 
The measured distributions exhibit enhancement at low $E_\gamma$ and around the Born-level M{\o}ller scattering angle in $\theta'_{\text{FSR}}$, consistent with soft radiative photon emission.
At larger photon energies, the cross section falls steeply. 
The solid contour in Fig.~\ref{fig:moll2} indicates the kinematic region where the NLO QED calculation predicts $d^2\sigma/(dE_\gamma\,d\theta'_{\text{FSR}}) > 2.2 \times 10^{-3}$~$\mu$b\, (MeV$\cdot$deg)$^{-1}$, which encloses above 95\% of distribution. 
The measured distribution populates the same region, confirming good agreement with the expectation for the double-differential cross section at all kinematic regions.
The consistency between the measured and predicted $\theta'_{\text{FSR}}$ distributions provides an additional, independent verification of the radiative photon detection. 
Since $\theta'_{\text{FSR}}$ reconstructs the pre-radiation scattering angle from the combined electron and photon momenta, its agreement with the Born-level M{\o}ller kinematics is most naturally explained if the detected photon is the final-state radiation photon associated with the scattered electron. 
A misidentified or spurious photon would shift $\theta'_{\text{FSR}}$ away from the expected elastic angle, producing a broader or displaced distribution. 
The observed agreement therefore provides additional evidence that the detected photons originate from radiative photon emission in the M{\o}ller process.
We note that the present measurement directly probes the hard real-photon emission spectrum above $E_\gamma = 35$~MeV. While the soft-photon region below the detector threshold, where the infrared cancelation between real and virtual corrections occurs, is limited by detector acceptance and resolution. 
The additional CM kinematics and combined statistical and systematic uncertainties for these distributions are presented in the Supplementary Material Sec.~\ref{sec:secB}~\cite{supl}.

\vspace{12pt}

\section{Conclusion}
In summary, we report the first direct detection of radiative photons in $e$-$e$ M{\o}ller scattering at electron beam energies of 1.1 and 2.2~GeV. 
The differential cross section $d\sigma/dE$ was measured at five center-of-mass scattering angles from $70^\circ$ to $90^\circ$, as a function of the energy of the radiated photon, the radiating electron, and the inclusive M{\o}ller electron. 
The double-differential cross section $d^2\sigma/(dE_\gamma\,d\theta'_{\text{FSR}})$ was also measured as a function of the energy of the radiated photon and the Born angle. 
The measured spectra are in good agreement with NLO QED predictions across all kinematic variables and beam energies, providing a direct experimental test of the real-photon emission component of the radiative correction procedures applied to M{\o}ller scattering. 
These corrections serve as an essential input to the radiative correction, luminosity determination and normalization of the PRad $e$-$p$ elastic scattering data used to extract the proton charge radius. 
The recently completed PRad-II experiment~\cite{PRadII} equipped with two GEM tracking planes is capable of improved photon identification, and will extend these measurements to the radiative elastic $e$-$p$ process.

\begin{acknowledgments}
This work was supported by U.S. Department of Energy , Office of Science under Contract DE-AC02-06CH11357, US National Science Foundation in NSF MRI PHY-1229153, and 
the U.S. Department of Energy, Office of Science, Office of Nuclear Physics under Contract No. 89243126CSC000213.
We thank the staff of Jefferson Laboratory for their support throughout the experiment data taking and all grant agencies for providing funding support to the authors. 
\end{acknowledgments}

\bibliography{bibliography}

\begin{thebibliography}{00}
\bibitem{Akushevich} I.~Akushevich, H.~Gao, A.~Ilyichev and M.~Meziane, Eur. Phys. J. A {\bf 51}, 104 (2015). 
\end{thebibliography}

\pagebreak
\clearpage

\setcounter{equation}{0}
\setcounter{figure}{0}
\setcounter{table}{0}
\setcounter{section}{0}
\setcounter{page}{1}
\makeatletter
\renewcommand{\theequation}{S\arabic{equation}}
\renewcommand{\thefigure}{S\arabic{figure}}
\renewcommand{\thetable}{S\arabic{table}}
\renewcommand{\thesection}{S-\Roman{section}}
\renewcommand{\bibnumfmt}[1]{[S#1]}
\renewcommand{\citenumfont}[1]{S#1}

\begin{center}
\textbf{\large Supplementary Material for The Direct Detection of Radiative Photons in Electron Scattering}
\end{center}
\section{Asymmetric M{\o}ller Rings}
\label{sec:supA}
\begin{figure}[!t]
\centerline{\includegraphics[width=0.85\columnwidth]{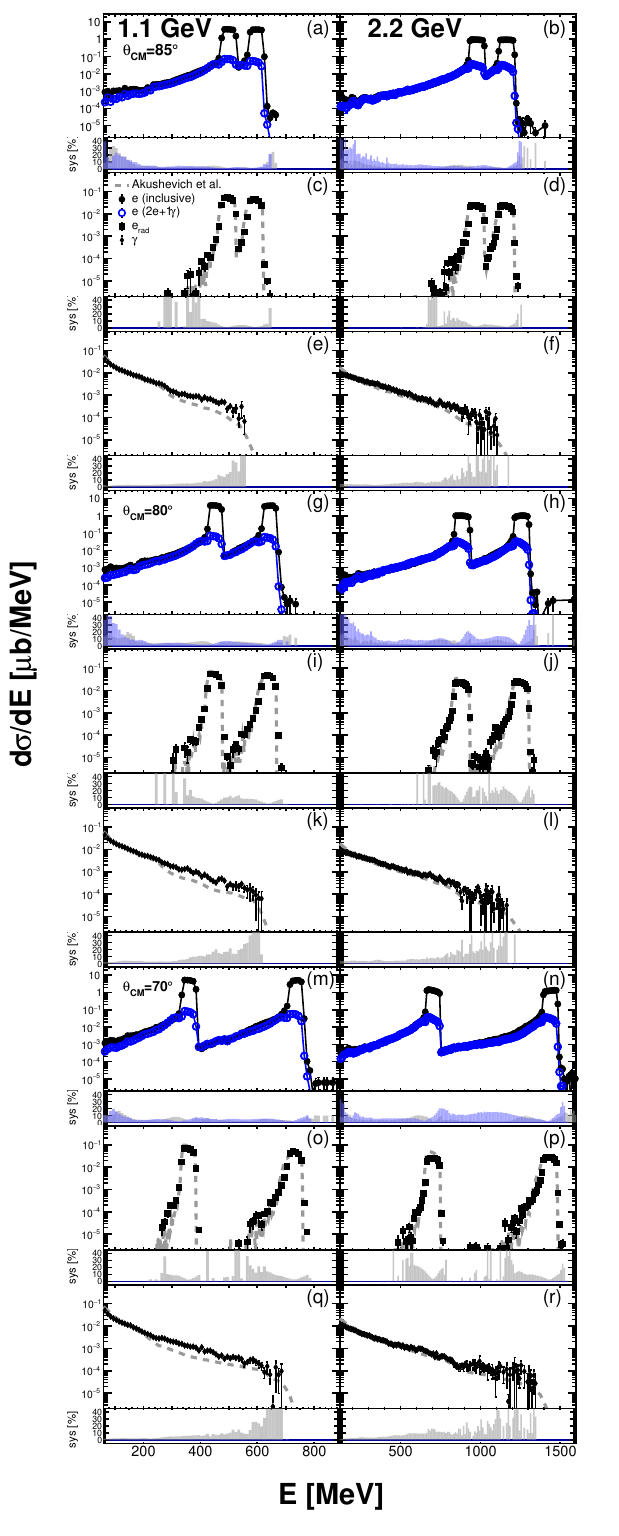}}
\caption{Differential cross sections $d\sigma/dE$ for three additional center-of-mass angles at beam energies
of 1.1~GeV (left) and 2.2~GeV (right). Panel (a,b,c,d,e,f) are for of
$\theta_{\text{CM}} = 85^\circ$, (g,h,i,j,k,l) are $80^\circ$ , and (m,n,o,p,q,r) are $70^\circ$. The solid circle are inclusive M{\o}ller electron spectrum and open circle are radiative M{\o}ller electron. The solid square are radiating electron. The solid diamonds are radiated photon. Dashed curves represents the NLO QED calculation~\cite{Akushevich}. The shaded bands under each panel shows the systematic uncertainty.}
\label{fig:5}
\end{figure}

In addition to the symmetric ($\theta_{\text{CM}} = 90^\circ$) and asymmetric ($\theta_{\text{CM}} = 75^\circ$) configurations presented in the main text, measurements were performed at three additional center-of-mass angles: $\theta_{\text{CM}} = 85^\circ$, $80^\circ$, and $70^\circ$. 
Figure~\ref{fig:5} shows the single-differential cross sections $d\sigma/dE$ for the inclusive M{\o}ller electron, the radiative M{\o}ller electron (2e+1$\gamma$), the radiating electron, and the radiated photon at these three angular settings. 
The inclusive spectrum (solid black markers) exhibits the characteristic two-peak structure that becomes increasingly pronounced with greater asymmetry as the forward and backward electron energies separate further. 
The radiative electron contribution (open blue markers) is visible beneath the inclusive peaks. 
The radiated photon spectra maintain the characteristic exponential decreasing observed in the main text. 
The measured cross sections are consistent with the NLO QED calculations, confirming that the radiative correction procedures remain valid across the full range of M{\o}ller kinematics accessible in this measurement. 

\begin{figure}[!t]
\centerline{\includegraphics[width=0.85\columnwidth]{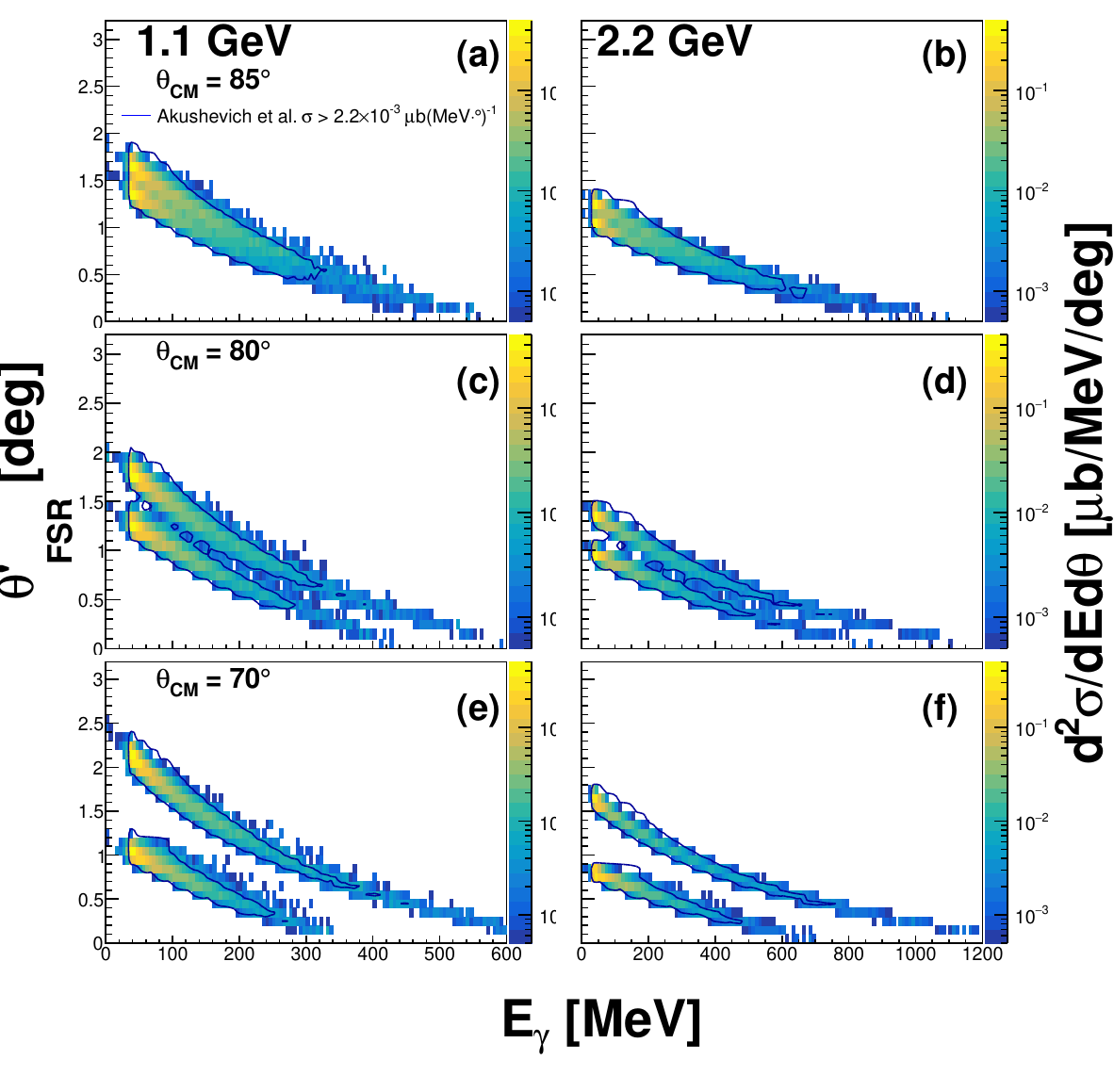}}
\caption{Double-differential cross sections $d^2\sigma/(dE_\gamma\,d\theta'_{\text{FSR}})$ at 1.1~GeV (left) and
2.2~GeV (right). (a,b) shows
$\theta_{\text{CM}} = 85^\circ$, (c,d) shows $80^\circ$, and (e,f) presents $70^\circ$. The dark contour line indicates the region where the NLO QED calculation of Akushevich~\textit{et al.}~\cite{Akushevich:2015toa} predicts $d^2\sigma/(dE_\gamma\,d\theta'_{\text{FSR}}) > 2.2 \times 10^{-3}$~$\mu$b\,(MeV$\cdot$deg)$^{-1}$.
}
\label{fig:6}
\end{figure}

Figure~\ref{fig:6} presents the corresponding double-differential cross sections
$d^2\sigma/(dE_\gamma\,d\theta'_{\text{FSR}})$ for the same three CM angular settings. 
The distributions exhibit the same qualitative features as those in Fig.~\ref{fig:moll2}.
The cross section is enhanced at low photon energies and around the Born-level M{\o}ller scattering angle in $\theta'_{\text{FSR}}$, with a steep falloff at higher $E_\gamma$.
The persistence of this pattern across all five angular settings demonstrates that the radiative photon emission structure is consistently reproduced by the measurement over the full kinematic range.

\begin{figure}[!b]
\centerline{\includegraphics[width=0.85\columnwidth]{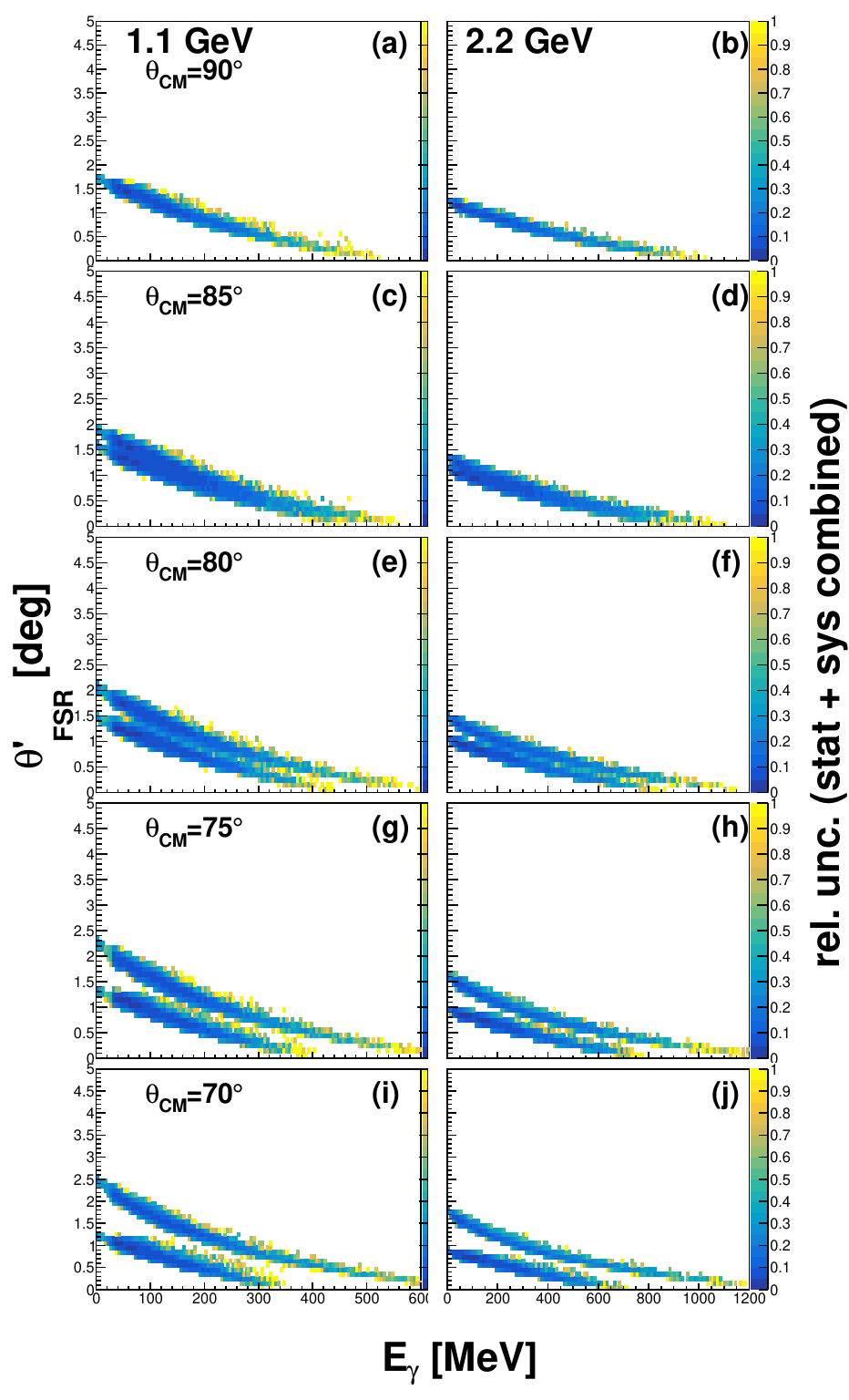}}
\caption{Combined relative uncertainty from statistical and systematic estimation for the double-differential
cross section $d^2\sigma/(dE_\gamma\,d\theta'_{\text{FSR}})$ for all five angular settings.}
\label{fig:7}
\end{figure}

\section{Systematic Uncertainty}
\label{sec:secB}

\begin{table*}
\centering
\small
\begin{tabular}{l c c c c c c c c}
\hline \hline
 & \multicolumn{4}{c}{1.1~GeV (\%)} & \multicolumn{4}{c}{2.2~GeV (\%)} \\
Source & $e_{\text{inclusive}}$ & $e (2e1\gamma)$ & $~e_{\text{rad}}~~$ & $\gamma$ & $e_{\text{inclusive}}$ & $e (2e1\gamma)$ & $~e_{\text{rad}}~~$ & $\gamma$ \\
\hline
Energy resolution       & 0.02 & 0.12 & 0.09 & 0.12 & 0.12 & 0.44 & 0.27 & 0.44 \\
Polar Angle cut     & 0.01 & 0.39 & 0.23 & 0.20 & 0.01 & 1.58 & 0.80 & 0.79 \\
$\theta_{\rm CM}$ window   & 0.16 & 0.68 & 0.58 & 0.63 & 0.13 & 1.36 & 0.85 & 1.43 \\
$\theta_{\rm CM}$ ring center offset   & 0.31 & 0.78 & 0.54 & 0.64 & 0.58 & 1.15 & 0.53 & 0.64 \\
HyCal $z$-position     & 0.02 & 0.28 & 0.15 & 0.17 & 0.02 & 0.31 & 0.10 & 0.26 \\
Coplanary cut     & 0.00 & 0.01 & 0.01 & 0.02 & 0.01 & 0.03 & 0.01 & 0.03 \\
Hit calibration $x$ position       & 0.01 & 0.24 & 0.18 & 0.29 & 0.03 & 0.30 & 0.33 & 0.33 \\
Hit calibration $y$ position       & 0.02 & 0.39 & 0.33 & 0.37 & 0.04 & 0.31 & 0.34 & 0.31 \\
Empty target background     & 0.01 & 0.56 & 0.17 & 0.44 & 0.01 & 0.50 & 0.16 & 0.48 \\
GEM inefficiency  & 0.01 & 0.21 & 0.03 & 0.78 & 0.01 & 0.30 & 0.01 & 1.06 \\
\hline
Simulation uncertainty  &  &  &  & 1 &  &  &  &  \\ \hline   
Total  & 1.06 & 1.37 & 1.38 & 1.70 & 1.17 & 2.54 & 1.73 & 2.42 \\ \hline
\hline
\end{tabular}
\caption{Per-source and total systematic uncertainty (\%) on the integrated cross-section, averaged across 5 rings.}
\label{tab:sys_integrated}
\end{table*}

Table~\ref{tab:sys_integrated} shows the systematic uncertainty of the integrated cross-section for different spectrum averaging over the five rings. 
In addition, Fig.~\ref{fig:7} shows the combined relative uncertainty for the double-differential cross section $d^2\sigma/(dE_\gamma\,d\theta'_{\text{FSR}})$ across all five angular settings, computed as $\delta_{\text{combined}} = \sqrt{\delta_{\text{stat}}^2 + \delta_{\text{sys}}^2}$ in each bin. 

\pagebreak

\end{document}